\documentclass[aps,prd,reprint,superscriptaddress,nofootinbib,floatfix]{revtex4-2}
\usepackage{amsmath,amssymb,graphicx,bm,braket}
\usepackage{dsfont}
\usepackage[dvipsnames,table]{xcolor}
\usepackage[colorlinks=true, pdfstartview=FitV, breaklinks=true]{hyperref}
\hypersetup{urlcolor=BlueViolet, citecolor=WildStrawberry, linkcolor=JungleGreen}
\usepackage{cleveref}
\AddToHook{cmd/appendix/before}{\crefalias{section}{appendix}}

\newcommand{\grasp}{\texttt{GRASP}}
\newcommand{\ratip}{\texttt{RATIP}}

\begin{document}

\title{Was the MARVEL Experiment Sensitive to the Migdal Effect?}

\author{Peter Cox}
\affiliation{ARC Centre of Excellence for Dark Matter Particle Physics, School of Physics,
The University of Melbourne, Victoria 3010, Australia}
\author{Matthew J. Dolan}
\affiliation{ARC Centre of Excellence for Dark Matter Particle Physics, School of Physics,
The University of Melbourne, Victoria 3010, Australia}
\author{Christopher McCabe}
\affiliation{Theoretical Particle Physics and Cosmology Group, Department of Physics, King's College London, UK}
\author{Harry M. Quiney}
\affiliation{School of Physics,
The University of Melbourne, Victoria 3010, Australia}

\begin{abstract}
The Migdal effect, the ionisation of an atom following a sudden nuclear recoil, is widely used to extend the sensitivity of dark matter direct-detection experiments, but has proved difficult to observe in neutron scattering. The MARVEL Collaboration recently reported a $5\sigma$ observation of the Migdal effect; however, their theoretical prediction, on which the Migdal interpretation rests, replaced the ionisation probabilities of hydrogen with those of helium, asserting without demonstration that the two agree. Using long-established results in atomic physics, we calculate the ionisation probability for atomic hydrogen, exact in the non-relativistic and sudden limits. In the signal region, it is around 100 times smaller than MARVEL's value. We find that the total predicted Migdal signal is reduced by a factor of~11, to 0.42 events, which, together with the expected background of 0.23 events, is difficult to reconcile with the 6 events observed. The MARVEL experiment therefore did not have the claimed sensitivity to the Migdal effect with the published data.
\newline
\end{abstract}

\maketitle

\section{Introduction}
\label{sec:intro}

The Migdal effect is a quantum-mechanical process in which the sudden recoil of an atomic nucleus leads to electronic excitation and/or ionisation~\cite{Migdal:1939, Migdal:1941, Feinberg:1941, Migdal:1977}. The theory of the Migdal effect rests on well-established atomic physics, and the effect was observed long ago in nuclear decays ($\alpha$~\cite{Rapaport1975, Rapaport1975-2, Fischbeck1975, Fischbeck1977} and $\beta$~\cite{Boehm1954, Berlovich1965, Couratin2012, Lienard2015, Fabian2018}). It has, however, proved challenging to observe directly in neutron scattering.

Interest in the Migdal effect was renewed by its application to direct dark matter searches~\cite{Vergados:2005dpd, Bernabei:2007jz}, which look for the recoil of an atomic nucleus struck by a dark matter particle~\cite{Lewin:1995rx}. While the probability of ionisation due to the Migdal effect is small, the emitted electron's energy can exceed the detector threshold when the nuclear recoil energy does not, enabling searches to be extended to lower dark matter masses~\cite{Ibe:2017yqa, Dolan:2017xbu}. The calibration of dark matter searches, which uses neutrons as a proxy for dark matter, together with the interest in observing an atomic physics effect predicted more than eighty years ago, has motivated a programme of experiments~\cite{Nakamura:2020kex,MIGDAL:2022yip,Xu:2023wev,Yi:2026fmf} aiming to observe the Migdal effect in neutron scattering for the first time.

Two experiments have published searches using high-flux neutron generators. A search in liquid xenon did not observe the predicted signal~\cite{Xu:2023wev}; however, it was subsequently shown that the experiment lacked sensitivity to the Migdal effect due to enhanced recombination between the overlapping nuclear-recoil and electron tracks~\cite{Xu:2025ksk,Xu:2026acq}. This enhanced recombination becomes relevant only at high nuclear recoil energies, far beyond the sub-keV recoils relevant for dark matter searches.

In contrast, the MARVEL Collaboration (hereafter shortened to MARVEL) has reported a $5\sigma$ observation of the Migdal effect using a gas-filled time projection chamber~\cite{Yi:2026fmf}. They directed 2.5\,MeV neutrons from a deuterium--deuterium generator at a mixture of 40\% helium and 60\% dimethyl ether (DME, CH$_3$OCH$_3$). The signature of the Migdal effect is a nuclear-recoil track and an electron track that share a common vertex. MARVEL identified six events with this topology, with an estimated background of $0.229\pm0.032\,(\mathrm{stat})\pm0.043\,(\mathrm{syst})$ events. Interpreting these events as due to the Migdal effect, they measured the probability for neutron scattering to produce a Migdal electron in the 5--10\,keV signal region to be $(4.9^{+2.6}_{-1.9})\times10^{-5}$. This is consistent with their theoretical estimate of $3.9\times10^{-5}$.

In this letter, we revisit the theoretical calculation of the Migdal event rate in DME and find that it is an order of magnitude smaller than that obtained by MARVEL. The main issue arises from their use of the ionisation probability for helium as a proxy for hydrogen, making the assumption that these are the same for high-energy neutrons. Here, we show that this is not the case by computing the exact, closed-form result for atomic hydrogen (within the sudden approximation and non-relativistic limit), which follows immediately from a result first derived by Bethe~\cite{Bethe:1930ku} almost a century ago. 

The ionisation probabilities for the remaining elements of interest (helium, carbon, oxygen) are computed using the Dirac--Hartree--Fock (DHF) method, as described in our earlier work~\cite{Cox:2022ekg}. In that work, we computed the ionisation probabilities for helium and carbon, which MARVEL used in their analysis. Here, we also compute the ionisation probabilities for oxygen, finding consistency at 30\% with those computed by MARVEL, who used the method of Ref.~\cite{Essig:2019xkx}.

Using the analytic ionisation probability for hydrogen and the DHF result for the other elements, we recompute the predicted Migdal event rate for the MARVEL experiment. In contrast to MARVEL's theoretical ionisation probability of $3.9\times 10^{-5}$, we find $3.6\times 10^{-6}$, a factor of 11 smaller. In terms of numbers of events, MARVEL predicted 4.6 Migdal events, expected 0.23 background events, and observed 6; we predict 0.42 Migdal events. The implication of our results is that the MARVEL experiment did not have the claimed sensitivity to the Migdal effect.

\section{Migdal ionisation probabilities}
\label{sec:formalism}

To compute the ionisation probabilities, we make two standard approximations, which MARVEL also assumed in their analysis~\cite{Yi:2026fmf}. First, we work in the sudden or impulse approximation, since the timescale for the neutron--nucleus collision is short compared with the characteristic response time of the electrons.\footnote{See Refs.~\cite{Talman:2006, NellenMondragon:2026thr} regarding the validity of this approximation.} Second, we treat each nucleus in DME as a free atom, neglecting molecular effects. This second approximation is justified because the MARVEL experiment is sensitive only to $\mathcal{O}$(keV) electrons. We return to discuss the validity of this approximation in \cref{sec:implications}.

Under the above approximations, the Migdal ionisation probability is most straightforwardly computed in the rest frame of the nucleus~\cite{Migdal:1977}, which, starting from rest, recoils with velocity $\bm{v}$ in the laboratory frame. In the nucleus rest frame it is the electron cloud that is boosted with velocity $-\bm{v}$, and the transition amplitude~is
\begin{equation}\label{eq:migdal_me}
    \mathcal{M} = \Big\langle \Psi_f \Big| \exp\Big( \frac{i}{\hbar}\,\bm{q} \cdot \sum_{j=1}^{N} \bm{r}_j \Big) \Big| \Psi_i \Big\rangle \,,
\end{equation}
where $\bm{q} = -m_e \bm{v}$ is the momentum boost of the electrons, $m_e$ is the electron mass, $\bm{r}_j$ is the position operator of the $j$-th of the $N$ electrons, and $\Psi_i$ and $\Psi_f$ are the initial and final electronic states of the atom at rest.

For helium, carbon, and oxygen recoils produced by 2.5\,MeV neutrons, the probability for multiple ionisation is significant. The relevant quantity is therefore the semi-inclusive probability~\cite{Cox:2022ekg}, which is the probability of emitting one above-threshold electron with energy~$E_e$ together with any number of sub-threshold electrons or bound excitations. We do not make the dipole approximation, which breaks down at these high recoil energies. Following Ref.~\cite{Cox:2022ekg}, for each atomic species $A$, we denote the differential semi-inclusive probability by
\begin{equation}\label{eq:dpde}
    \frac{\mathrm{d}p_v^A}{\mathrm{d}E_e} = \sum_{n\kappa} \frac{\mathrm{d}p_v^A(n\kappa \to E_e)}{\mathrm{d}E_e}\;,
\end{equation}
where the sum runs over the occupied orbitals in the atomic ground state, with quantum numbers $(n,\kappa)$, and $A \in \{\mathrm{H}, \mathrm{He}, \mathrm{C}, \mathrm{O}\}$ for DME. The electron energy $E_e$ is defined in the laboratory frame.

The double-differential cross-section to produce a nuclear recoil with energy $E_R$ and an ionisation electron with energy $E_e$ (in the laboratory frame) for each species factorises~as
\begin{equation}\label{eq:factorised}
    \frac{\mathrm{d}^2 \sigma^A}{\mathrm{d}E_R\, \mathrm{d}E_e} = \frac{\mathrm{d}\sigma^A_s}{\mathrm{d}E_R}\, \frac{\mathrm{d}p_v^A}{\mathrm{d}E_e} \,,
\end{equation}
where $\mathrm{d}\sigma^A_s/\mathrm{d}E_R$ is the differential cross-section for neutron--nucleus reactions.

At the incident neutron energy of $E_n = 2.5\,\mathrm{MeV}$, $\mathrm{d}\sigma^A_s/\mathrm{d}E_R$ reduce to the elastic scattering cross-sections since the first excited nuclear states of $^{12}$C and $^{16}$O at 4.44\,MeV~\cite{KELLEY201771} and 6.05\,MeV~\cite{TILLEY19931} lie above the 2.3\,MeV available in the centre-of-mass frame, $^{4}$He has no bound excited state, and both radiative capture and the $^{16}$O$(n,\alpha)^{13}$C reaction are negligible~\cite{Nobre:2026}. Following MARVEL, we take the cross-sections from ENDF/B-VIII.0~\cite{Brown:2018}. We have checked that ENDF/B-VIII.1~\cite{Nobre:2026} gives identical results, while JENDL-5~\cite{Iwamoto:2023oao} gives identical results for H, agrees within $1\%$ for $^{4}$He and $^{16}$O, and within $5\%$ for $^{12}$C.

\subsection{Hydrogen: analytic ionisation probability}
\label{sec:hydrogen}

The differential ionisation probability for atomic hydrogen can be obtained exactly within the non-relativistic sudden approximation. For the derivation in this subsection, it is convenient to work in Hartree atomic units ($\hbar\!=\!m_e\!=\!a_0\!=\!e=1$, where $a_0$ is the Bohr radius and $e$ is the elementary charge). We denote the momentum of the emitted electron in the nucleus rest frame by $\bm{k}$ and the angle between $\bm{k}$ and $\bm{q}$ by $\theta_{\mathrm{nuc}}$. We keep the nuclear charge as $Z$ in both the bound state and the Coulomb continuum, so that the results apply to any hydrogen-like system; for hydrogen, $Z = 1$.

The Coulomb wave state of momentum $\bm{k}$, which satisfies incoming-wave boundary conditions and is normalised as
$\braket{\psi^{-}_{\bm{k}}|\psi^{-}_{\bm{k}'}} = (2\pi)^3\,\delta^3(\bm{k}-\bm{k}')$, is
\begin{equation}
    \psi^{-}_{\bm{k}}(\bm{r})= e^{-\pi\eta/2} \Gamma(1-i\eta) e^{i\bm{k}\cdot\bm{r}} {}_1F_1\left( i\eta;1;-i(kr+\bm{k}\cdot{\bm{r}})\right) \,,
    \end{equation}
where $k=|\bm{k}|$, $r=|\bm{r}|$, $\eta=-Z/k$ is the Sommerfeld parameter, $\Gamma$ is the gamma function, and $_1F_1$ is the confluent hypergeometric function of the first kind. We consider ionisation from the ground state, whose wavefunction in these units is $\psi_{1s}(r)=e^{-Zr} Z^{3/2}/\sqrt{\pi}$. 

In the rest frame of the nucleus, the double-differential probability and transition amplitude are
\begin{align}
    \frac{\mathrm{d}^2p_v^{\mathrm{H}}}{\mathrm{d}k\,\mathrm{d}\cos\theta_{\mathrm{nuc}}} &= \frac{k^2}{4\pi^2} \left|\mathcal{M} \right|^2 , \\
    \mathcal{M} &= \int d^3r \left( \psi_{\bm{k}}^{-}(\bm{r}) \right)^{*} e^{i\bm{q}\cdot\bm{r}} \,\psi_{1s}(r) \,.
\end{align}
This integral can be performed using the results of Nordsieck~\cite{Nordsieck:1954zz}. We obtain
\begin{widetext}
\begin{equation}\label{eq:H_double}
    \frac{\mathrm{d}^2p_v^{\rm H}}{\mathrm{d}k\,\mathrm{d}\cos\theta_{\mathrm{nuc}}} = \frac{2^7 Z^6 k q^2 \big[ (q-k\cos\theta_{\mathrm{nuc}})^2 + Z^2 \cos^2\theta_{\mathrm{nuc}} \big]\, e^{-2\phi Z/k}}{\big( 1 - e^{-2\pi Z/k} \big) \big[ (q+k)^2 + Z^2 \big] \big[ (q-k)^2 + Z^2 \big] \big[ Z^2 + q^2 + k^2 - 2qk\cos\theta_{\mathrm{nuc}} \big]^4} \,,
\end{equation}
\end{widetext}
where $\phi = \arctan((k+q)/Z) + \arctan((k-q)/Z)$, a result originally from~\cite{MasseyMohr1933} (although surely known previously to Bethe).

Integrating over $\cos\theta_{\mathrm{nuc}}$ gives the closed form obtained by Bethe~\cite{Bethe:1930ku},
\begin{equation}\label{eq:H_single}
    \frac{\mathrm{d}p_v^{\rm H}}{\mathrm{d}k} = \frac{2^8}{3}\, \frac{Z^6 k q^2 \big( Z^2 + k^2 + 3q^2 \big)\, e^{-2\phi Z/k}}{\big( 1 - e^{-2\pi Z/k} \big) \big[ (q+k)^2 + Z^2 \big]^3 \big[ (q-k)^2 + Z^2 \big]^3} .
\end{equation}
We have checked that this analytic result agrees within numerical accuracy with the partial-wave calculations~\cite{Bell:2023uvf,Li:2026hjs}. In \cref{app:HBound}, we also give the bound-state excitation probabilities and show that together with \cref{eq:H_single} they satisfy unitarity.

The electron momentum in the laboratory frame is $\bm{p}=\bm{k}-\bm{q} = \bm{k} + \bm{v}$, which can appreciably differ from the momentum in the nucleus rest frame when $v$ is comparable to $p$. The MARVEL analysis window corresponds to electron momenta of $p\simeq 19$--$27$ in atomic units, while $2.5$\,MeV neutrons produce proton recoils with $v$ up to~$10$, where $v$ is in units of $\alpha c$, with~$\alpha$ the fine-structure constant. Consequently, the effect of transforming between the two frames cannot be neglected and we need to re-express \cref{eq:H_double} in the laboratory frame.

Since the laboratory-frame electron momentum is a shift of the nucleus-frame electron momentum, $\mathrm{d}^3k=\mathrm{d}^3p$ and
\begin{equation}
    \mathrm{d}p\,\mathrm{d}\cos\theta_{\mathrm{lab}} = \frac{k^2}{p^2} \mathrm{d}k\,\mathrm{d}\cos\theta_{\mathrm{nuc}} \,,
\end{equation}
where $\theta_{\mathrm{lab}}$ is the angle between $\bm{p}$ and $\bm{v}$. Then, using the relations $k^2=p^2+v^2-2v p\cos\theta_{\mathrm{lab}}$ and $k\cos\theta_{\mathrm{nuc}} = v - p\cos\theta_{\mathrm{lab}}$ in \cref{eq:H_double} yields the double-differential probability in terms of laboratory-frame quantities:
\begin{widetext}
\begin{equation}\label{eq:H_lab}
    \frac{\mathrm{d}^2 p^{\mathrm{H}}_v}{\mathrm{d}p\, \mathrm{d}\cos\theta_{\rm{lab}}} = \frac{2^7 Z^6 v^2 p^2  \left[ Z^2 (v-p\cos\theta_{\mathrm{lab}})^2 + k^2p^2\cos^2\theta_{\mathrm{lab}} \right] e^{-2\phi Z/k}}{ k^3 \big( 1 - e^{-2\pi Z/k} \big) \big[ (v+k)^2 + Z^2 \big] \big[ (v-k)^2 + Z^2 \big] (Z^2 + p^2)^4} \,,
\end{equation}
\end{widetext}
where $k=\sqrt{p^2+v^2-2pv\cos\theta_{\mathrm{lab}}}$ and $\phi = \arctan((k+v)/Z) + \arctan((k-v)/Z)$. Neither the integral over $p$ nor that over $\cos\theta_{\mathrm{lab}}$ has a closed form that we were able to obtain, so we evaluate them numerically.

In the remainder of the paper, we revert to conventional units in which energies are quoted in keV, using $E_e = p^2 E_h/2$ and $\mathrm{d}p_v^{\rm H}/\mathrm{d}E_e = (p E_h)^{-1}\,\mathrm{d}p_v^{\rm H}/\mathrm{d}p$, where $E_h = 27.211\,\mathrm{eV}$ is the Hartree energy, and $p$ is the electron momentum in atomic units.

\subsection{Comparison with MARVEL}
\label{sec:comparison}

To facilitate a direct comparison with the ionisation probabilities used by MARVEL, we consider the Migdal probability per elastic scatter of species~$A$, defined as:
\begin{equation}
    \frac{\mathrm{d}P^A_{\rm Migdal}}{\mathrm{d}E_e} = \frac{1}{\sigma^A_{s}} \int_{E_{R,A}^{\rm th}}^{E_{R,A}^{\rm max}} \mathrm{d}E_R\, \frac{\mathrm{d}\sigma^A_{s}}{\mathrm{d}E_R}\, \frac{\mathrm{d}p_v^A}{\mathrm{d}E_e} \,,
    \label{eq:dPAMigdal}
\end{equation}
where $E_{R,A}^{\rm max} = 4 m_n m_A E_n/(m_n+m_A)^2$ is the kinematic endpoint, with $m_n$ and $m_A$ the neutron and nuclear masses, and $\sigma^A_{s}$ is the total elastic neutron--nucleus cross-section at $E_n=2.5$\,MeV. The threshold $E_{R,A}^{\rm th}$ is the recoil energy that deposits 35\,keVee (electron equivalent), the MARVEL analysis threshold.\footnote{We compute the quenching factors with SRIM~\cite{Ziegler:2010bzy}. The resulting thresholds, $E_{R,A}^{\rm th} = 35.6,\, 38.7,\, 46.0$, and $49.7$\,keV for H, He, C, and O, lie within 5\% of those presented by MARVEL~\cite{Yi:2026fmf}. The difference changes $\mathrm{d}P^A_{\rm Migdal}/\mathrm{d}E_e$ by less than 1\%.}

\begin{figure}[t!]
    \includegraphics[width=0.98\columnwidth]{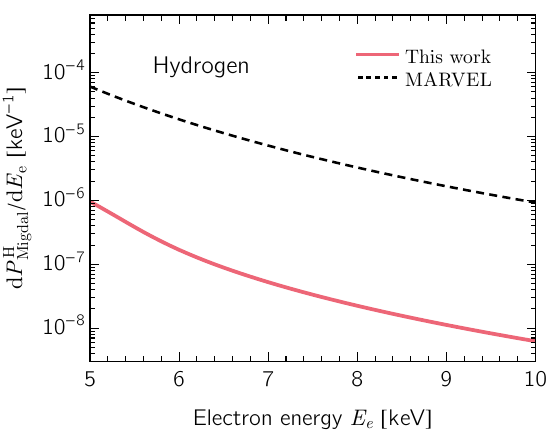}
    \caption{Comparison of our Migdal ionisation probability per elastic scatter for hydrogen in the laboratory frame with that in  Extended Data Fig.~1 of MARVEL~\cite{Yi:2026fmf}.}
    \label{fig:MarvelCompH}
\end{figure}

MARVEL did not directly calculate the Migdal probability for hydrogen and instead used the semi-inclusive transition probability for helium as a substitute, simply stating that the two agree for high-energy incident neutrons (Supplementary Note~1 of Ref.~\cite{Yi:2026fmf}). A priori, we see no reason for this to be the case, and our explicit calculations show that it is not. \Cref{fig:MarvelCompH} compares the $\mathrm{d}P^{\rm{H}}_{\rm Migdal}/\mathrm{d}E_e$ shown by MARVEL in Extended Data Fig.~1~\cite{Yi:2026fmf} with our laboratory-frame calculation. The MARVEL curve is larger by a factor that increases from~$63$ at $5$\,keV to~$148$ at $10$\,keV.

\begin{figure}[t!]
    \includegraphics[width=0.98\columnwidth]{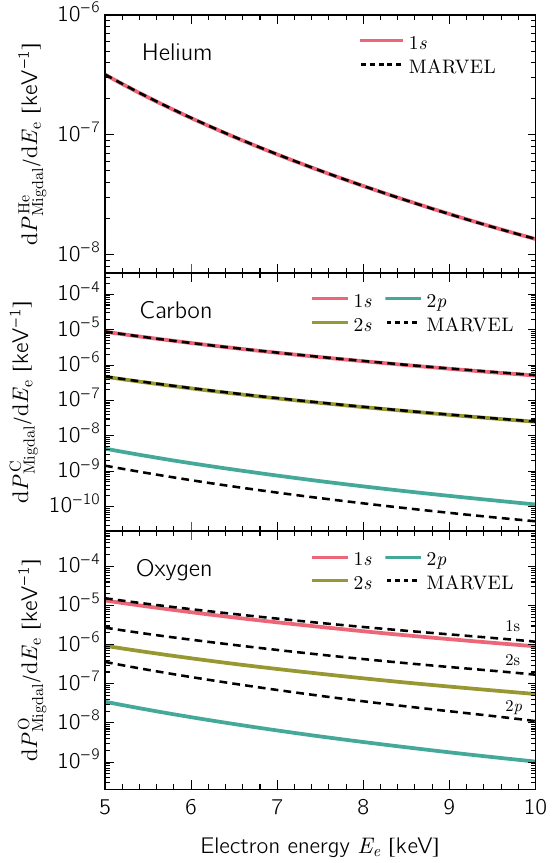}
    \caption{Comparison of our Migdal ionisation probabilities (solid coloured lines) with those in Extended Data Fig.~1 of MARVEL~\cite{Yi:2026fmf} (black dashed) for helium (upper), carbon (middle), and oxygen (lower).}
    \label{fig:HeCO}
\end{figure}

For helium and carbon we take the semi-inclusive ionisation probabilities, $\mathrm{d}p_v^A/\mathrm{d}E_e$, from our earlier work~\cite{Cox:2022ekg}; here, we compute those for oxygen using the same method. The atomic wavefunctions are determined using the multi-configuration Dirac--Hartree--Fock method as implemented in \grasp~\cite{Jonsson:2007,Jonsson:2013,Fischer:2019} and \ratip~\cite{Fritzsche:2012} for the bound and continuum orbitals, respectively. We do not include orbital relaxation, consistent with the sudden approximation. The probabilities are computed in the rest frame of the nucleus. We estimate that accounting for the shift to the laboratory frame gives only a 5\% correction to the ionisation probability for helium, when integrated over the relevant analysis window, and 1\% for carbon and oxygen (see~\cref{app:frames}). We therefore neglect the transformation to the laboratory frame for all elements except hydrogen. The tabulated ionisation probabilities from our calculations are publicly available~\cite{Git_results}.

\Cref{fig:HeCO} compares $\mathrm{d}P^A_{\rm Migdal}/\mathrm{d}E_e$ species-by-species and shell-by-shell with those presented by MARVEL~\cite{Yi:2026fmf}. For helium and carbon, both calculations use the atomic probabilities of Ref.~\cite{Cox:2022ekg}, so any differences arise from how the tables are used or from other factors entering \cref{eq:dPAMigdal}. For helium (upper panel), our results agree to within~$1\%$ over the ionisation electron energy range of 5--10\,keV. For carbon (middle panel), the $1s$ and $2s$ shells agree well, but the MARVEL~$2p$ probability lies below ours. The deficit is consistent with the omission of the~$2p_{1/2}$ channel, which our tables list separately from~$2p_{3/2}$~\cite{Git_results}. However, this has a negligible impact on the probability summed over shells, and we find agreement at approximately $2.5\%$ over the 5--10\,keV range, comparable to the precision with which the curves can be read from Extended Data Fig.~1 of Ref.~\cite{Yi:2026fmf}.

Semi-inclusive probabilities were not previously available for oxygen, so MARVEL used an approach based on the method of Ref.~\cite{Essig:2019xkx}. The lower panel of \cref{fig:HeCO} compares the resulting shell-by-shell probabilities with ours. Every shell differs from our calculation: at $E_e = 5$\,keV the MARVEL probability exceeds ours by a factor of $1.2$ for $1s$, $3.0$ for $2s$ and $10.6$ for $2p$. The probability summed over shells is larger by 25--45\% over the 5--10\,keV range.

\begin{table}[b!]\centering
 \begin{ruledtabular}
    \begin{tabular}{lccc}
        & $ P^A_{\rm Migdal}$ (this work) & $ P^A_{\rm Migdal}$ (MARVEL) & ratio \\
         \noalign{\vskip 2pt}
        \colrule
        \noalign{\vskip 2pt}
        H & $6.0\times10^{-7}$ & $5.5\times10^{-5}$ & 92\\
        He & $4.1\times10^{-7}$ & $4.1\times 10^{-7}$ & 1.0 \\
        C  & $1.3\times10^{-5}$ & $1.3\times 10^{-5}$ & 1.0 \\
        O  & $2.2\times10^{-5}$ & $2.9\times 10^{-5}$ & 1.3\\
    \end{tabular}
 \end{ruledtabular}
    \caption{Migdal probabilities per elastic scatter, integrated over $5\,\mathrm{keV}\le E_e\le10\,\mathrm{keV}$, for each atomic species in DME. We compare our results with those obtained from Extended Data Fig.~1 of MARVEL~\cite{Yi:2026fmf}. The final column gives the ratio MARVEL/this work.}
    \label{tab:MarvelEstimate}
\end{table}

To summarise the results of this section, we present the values of \cref{eq:dPAMigdal} for each species integrated over the analysis window:
\begin{equation}\label{eq:PA}
    P^A_{\rm Migdal} = \int_{5\,\mathrm{keV}}^{10\,\mathrm{keV}} \mathrm{d}E_e\,
    \frac{\mathrm{d}P^A_{\rm Migdal}}{\mathrm{d}E_e} \,.
\end{equation}
\Cref{tab:MarvelEstimate} compares our values with those obtained from Extended Data Fig.~1 of Ref.~\cite{Yi:2026fmf}. For helium and carbon the results are in agreement; for oxygen the MARVEL value is 1.3 times ours; and for hydrogen it exceeds ours by a factor of 92.

\section{Implications for the MARVEL observation}
\label{sec:implications}

MARVEL searched for events in which a nuclear recoil above 35\,keVee and an electron with $5\,\mathrm{keV}\le E_e\le10\,\mathrm{keV}$ share a common vertex. After further track-shape selections, they identified six candidates among $n^{\rm NR}_{\rm tot} = 8.17\times10^5$ nuclear recoils, with an expected background of $0.229\pm0.032\,(\mathrm{stat})\pm0.043\,(\mathrm{syst})$ events. Correcting for the reconstruction selection efficiency for electron recoils, $\varepsilon_{\rm ER} = 14.4\% \pm 0.1\%\,(\mathrm{stat}) \pm 1.9\%\,(\mathrm{syst})$, they infer $P_{\rm Migdal} = (4.9^{+2.6}_{-1.9})\times10^{-5}$~\cite{Yi:2026fmf}.

The corresponding theoretical prediction is
\begin{equation}\label{eq:P}
    P_{\rm Migdal}
    = \frac{\sum_A n_A\,\sigma^A_s\,P^A_{\rm Migdal}}
           {\sum_A n_A\,\sigma^A_s(E_R > E^{\rm th}_{R,A})} \,,
\end{equation}
where $n_A$ is the number of atoms of species $A$ per gas molecule, $(n_{\rm H}, n_{\rm He}, n_{\rm C}, n_{\rm O}) = (3.6, 0.4, 1.2, 0.6)$ for 40\% He and 60\% DME, and the denominator counts only recoils above the nuclear-recoil threshold. 

MARVEL quoted a theoretical prediction of $3.9\times10^{-5}$.\footnote{Note that using the MARVEL ionisation probabilities in \cref{tab:MarvelEstimate}, we obtain $P_{\rm Migdal}=4.4\times10^{-5}$, which differs from their quoted value of $3.9\times10^{-5}$. We obtain their quoted value if the species are weighted by $n_A$ alone, rather than by $n_A\sigma^A_s$ as in \cref{eq:P}.} Using our ionisation probabilities, we find $P_{\rm Migdal} = 3.6\times10^{-6}$, a factor of 11 below the MARVEL prediction and a factor of 14 below their inferred value from data. The expected number of Migdal events is $N_{\rm Migdal} = \varepsilon_{\rm ER}\,n^{\rm NR}_{\rm tot}\,P_{   \rm Migdal}$. Our calculation of $P_{\rm Migdal}$ gives a prediction of 0.42 events, compared with the MARVEL prediction of 4.6. The composition of Migdal signal events also differs. Hydrogen contributes approximately 92\% of the MARVEL prediction, whereas in our calculation carbon contributes~57\%, oxygen~29\% and hydrogen only~12\%.

To conclude our discussion, we explore effects that could potentially bridge the factor of~14 between our calculation and the value MARVEL inferred from data. First, the reconstruction selection efficiency for electron recoils, $\varepsilon_{\rm ER}$, was evaluated with simulated electrons drawn from MARVEL's predicted electron-energy spectrum, which is dominated by hydrogen, so may differ somewhat for ours. A change comparable to the quoted uncertainty would change $N_{\rm Migdal}$ by 13\%; even in the unrealistic limit of a perfect efficiency, $N_{\rm Migdal}$ would increase by at most a factor of seven. Second, MARVEL measured a neutron spectrum peaked at 2.5\,MeV at $87^\circ$ to the deuteron beam~\cite{Yi:2026fmf}, where the spread of neutron energies from deuterium--deuterium generators is typically 2\% (FWHM)~\cite{MIGDAL:2022yip,waltz2016}. Shifting the neutron energy to 2.45\,MeV or 2.55\,MeV changes $N_{\rm Migdal}$ by $-8\%$ or $+6\%$, respectively. Third, the results above do not account for the electron energy resolution, quoted by MARVEL as 26.5\% FWHM at 5.9\,keV and scaling as $E_e^{-1/2}$. Including it increases $N_{\rm Migdal}$ by~12\%. 

The prediction is most sensitive to the electron energy threshold. The electron energy is reconstructed after removing pixels within $4\sigma$ of the fitted nuclear-recoil track~\cite{Yi:2026fmf}, so any nuclear-recoil charge outside this region could be attributed to the electron, lowering the effective threshold. For a Gaussian transverse profile, a fraction of about $6\times10^{-5}$ of the nuclear-recoil charge lies outside this region. Even counting the whole track of a carbon recoil at the 0.7\,MeV endpoint, this is at most 0.05\,keV. As an illustration, lowering the threshold by 0.5\,keV, ten times this value, increases $N_{\rm Migdal}$ by only $52$\% ($71$\% with the energy resolution included). Conversely, removing the start of the electron track along with the nuclear-recoil track could raise the effective threshold, which would increase the tension further. None of the above effects can reasonably account for the factor of~14 difference between our calculation of $P_\mathrm{Migdal}$ and the MARVEL-inferred value.

Finally, we address whether the theoretical modelling could be improved further. The main open question is the size of molecular effects. Within the MARVEL analysis window, the Migdal probability is dominated by ionisation from the~$1s$ orbital (see~\cref{fig:HeCO}) and is therefore expected to be insensitive to the molecular environment for all atoms with the exception of hydrogen. To account for the events observed by MARVEL, molecular effects would need to enhance the Migdal probability for hydrogen by a factor of approximately~100. This seems implausible. For comparison, molecular binding in H$_2$ increases the photoionisation cross-section at $5$--$8$\,keV by approximately $45\%$ per atom relative to atomic hydrogen~\cite{PhysRevA.9.1143}. We leave a more precise quantification of molecular effects to future work.

\section{Outlook}

Has the Migdal effect been robustly detected? According to the calculations of the ionisation probabilities we have presented, which include the exact result for atomic hydrogen within the sudden approximation and non-relativistic limit, the answer is no. 

MARVEL's theoretical calculation overestimated the expected number of Migdal events by a factor of~11. The experiment therefore did not have the claimed sensitivity to the Migdal effect: with~0.42 signal events according to our calculation and~0.23 background events expected, the probability of observing the six or more events required for a~$5\sigma$ discovery is~$6\times10^{-5}$. Further work is needed to understand the origin of the six observed events. 

\begin{acknowledgments}
We thank Henrique Ara{\'u}jo and Pawe{\l} Majewski for comments on the manuscript. This work was supported in part by the Australian Research Council through the ARC Centre of Excellence for Dark Matter Particle Physics, CE200100008. C.M. acknowledges support from the UK's Science and Technology Facilities Council and, in the interests of transparency, declares that he is a member of the MIGDAL Collaboration. This work used LLMs for coding assistance; all results are the responsibility of the authors and all semi-colons are our own. 

Data access statement: All theoretical derivations are available within the paper. Tabulated values of the transition probabilities from our calculations are openly available~\cite{Git_results}.
\end{acknowledgments}

\appendix
\section{Unitarity test for hydrogen}
\label{app:HBound}

The probability for a transition to a bound excited state via the Migdal effect also has a simple closed-form expression for hydrogen. As with the ionisation probability, this result was first derived by Bethe in Ref.~\cite{Bethe:1930ku} using parabolic coordinates, and has subsequently been computed by several groups using a variety of methods~\cite{Ruijgrok:1983,Barut:1989,Wauters:1997,Talman:2006}. We refer to those references for details of the derivation.

The probability for a transition from the ground ($1s$) state to an excited state with principal quantum number~$n$ (summed over~$l$) is given by
\begin{multline}
    p^\mathrm{H}_v(1s \to n) = \frac{2^8}{3} Z^8 n^7 v^2  \left( Z^2 (n^2 - 1) + 3(n v)^2 \right) \\
    \times \frac{ \left[ Z^2 (n-1)^2 + (n v)^2 \right]^{n-3} }{ \left[ Z^2 (n+1)^2 + (n v)^2 \right]^{n+3} } \,.
\end{multline}
For $n=1$, this reduces to the probability for no electronic transition:
\begin{equation}
    p^\mathrm{H}_v(1s \to 1s) = \left( \frac{16 Z^4}{(v^2 + 4 Z^2)^2} \right)^2 \,.
\end{equation}

\begin{figure}[ht]
    \includegraphics[width=0.95\columnwidth]{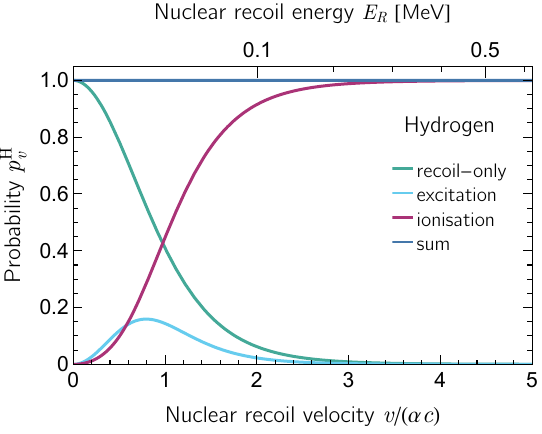}
    \caption{Integrated transition probabilities for hydrogen, as a function of the recoil velocity of the nucleus. The sum of all processes (dark blue curve) equals one.}
    \label{fig:H_integrated}
\end{figure}

\Cref{fig:H_integrated} shows the total probabilities for ionisation (purple), excitation (cyan), and no electronic transition (green) as a function of the recoil velocity of the nucleus. Note that integrating either the nucleus-rest-frame result (\cref{eq:H_single}) or the laboratory-frame result (\cref{eq:H_lab}) gives the same total ionisation probability, as it must, since the boost only relabels the final electron momentum; this provides an additional check of~\cref{eq:H_lab}. The sum of all processes (dark blue curve) equals one, as required by unitarity.

\section{Laboratory and nucleus rest frames}
\label{app:frames}

\begin{figure}[t]
    \includegraphics[width=0.95\columnwidth]{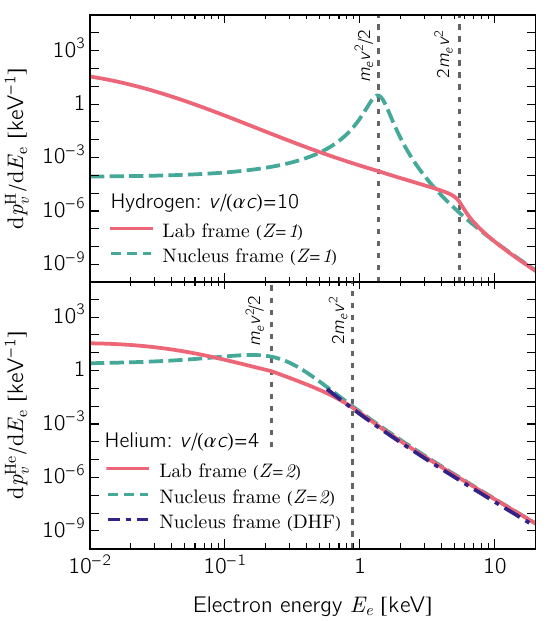}
    \caption{Differential Migdal ionisation probabilities in the laboratory and nucleus rest frames for hydrogen (upper panel) and helium (lower panel) recoiling at their kinematic endpoints, $v = 10$ and $4.0$ in units of $\alpha c$, respectively. In the lower panel we show the hydrogenic result with $Z=2$ together with our Dirac--Hartree--Fock probability in the nucleus rest frame. Dashed grey lines indicate $E_e = \tfrac{1}{2} m_e v^2$ and $E_e = 2m_e v^2$.}
    \label{fig:frames}
\end{figure}

In this appendix, we quantify the impact of the laboratory-frame correction and argue that it is negligible for all elements except hydrogen. 

First, the upper panel of \cref{fig:frames} compares the hydrogen differential ionisation probabilities in the laboratory and nucleus rest frames for a nuclear-recoil velocity of $v = 10\alpha c$, which is the kinematic endpoint for 2.5\,MeV incident neutrons. In the nucleus rest frame, the spectrum peaks at $E_e \simeq \tfrac12 m_e v^2 \approx 1.4$\,keV. Since the electron momentum in the laboratory frame is $\bm{p} = \bm{k} + m_e \bm{v}$, this peak is mapped onto laboratory-frame momenta between $p\simeq0$ and $p\simeq2m_ev$. The laboratory-frame spectrum thus has an edge at $E_e \simeq 2 m_e v^2\approx 5.4$\,keV, which is the maximum energy that a heavy particle can transfer to a free electron at rest. 

The frame shift is important only for electron energies close to or below this edge, as \cref{fig:frames} shows. This edge lies within the MARVEL analysis window ($5\,\mathrm{keV}\le E_e\le10\,\mathrm{keV}$) only for $E_R \gtrsim 2.3$\,MeV, and hence the frame correction is driven by recoils close to the kinematic endpoint. Integrating over the analysis window and recoil spectrum, we find that neglecting the frame correction underestimates the Migdal probability per elastic scatter for hydrogen by~41\%.

The lower panel of \cref{fig:frames} shows the same comparison for helium at its kinematic endpoint ($v=4.0 \alpha c$), using the hydrogenic expressions with $Z = 2$ for each of the two~$1s$ electrons. Also shown (above $E_e=0.5$\,keV) is our semi-inclusive probability computed using DHF wavefunctions~\cite{Cox:2022ekg}. The hydrogenic approximation gives roughly 1.4 times the DHF result and reproduces the shape of the spectrum sufficiently well to estimate the frame correction. The nucleus-frame peak is present at $E_e \simeq \tfrac12 m_e v^2 -E_b \approx 0.16$\,keV, with $E_b=Z^2(13.6\,\mathrm{eV})$, but is less pronounced than for hydrogen due to the lower maximum recoil velocity and there is no significant edge in the laboratory frame spectrum. 
The frame correction is therefore smaller and, after integrating over the recoil spectrum and the analysis window, decreases the probability by only 5\% relative to the na\"ive nuclear-frame value.

For carbon and oxygen, the maximum recoil velocities are even lower, and the same hydrogenic estimate for the $1s$ shell, with $Z = 6$ and $8$, respectively, gives a frame correction of 1\% for both. We therefore neglect the frame correction for all elements except hydrogen.

\bibliography{Migdal}
\end{document}